%% file: manuscript.tex
\documentclass[11pt,a4paper]{article}
\usepackage[margin=25mm,headheight=14pt]{geometry}
\usepackage[T1]{fontenc}
\usepackage{lmodern,graphicx,amsmath,amssymb,booktabs,tabularx,array,microtype}
\usepackage[numbers,sort&compress]{natbib}
\usepackage[hidelinks]{hyperref}
\usepackage{fancyhdr}
\hypersetup{pdftitle={Therapist-Calibrated Virtual Reality for Rotator Cuff Injury Rehabilitation: Individualised Reaching Targets, Self-Directed Practice, and Movement Recording},pdfauthor={Tianbin Hu, Qingqi Zhang, Yaqun Wang, Guanying Huo, Ning Ma}}
\begin{document}
\thispagestyle{plain}
\begin{flushleft}
{\Large\bfseries Therapist-Calibrated Virtual Reality for Rotator Cuff Injury Rehabilitation: Individualised Reaching Targets, Self-Directed Practice, and Movement Recording\par}
\medskip
{\large Tianbin Hu$^{1,2,\dagger}$, Qingqi Zhang$^{3,\dagger}$, Yaqun Wang$^{4}$, Guanying Huo$^{5,*}$, Ning Ma$^{3,6,*}$\par}
\medskip
\small
$^{1}$College of Artificial Intelligence and Automation, Hohai University, Changzhou, 213200, Jiangsu, China\par
$^{2}$Zhejiang Provincial People's Hospital (Affiliated People's Hospital), Hangzhou Medical College, Hangzhou, 310014, Zhejiang, China\par
$^{3}$Hangzhou Institute of Medicine, Chinese Academy of Sciences, Hangzhou, 310018, Zhejiang, China\par
$^{4}$Department of Rehabilitation Medicine, Tongde Hospital of Zhejiang Province, Hangzhou, 310012, Zhejiang, China\par
$^{5}$College of Information Science and Engineering, Hohai University, Changzhou, 213200, Jiangsu, China\par
$^{6}$Research Center for Psychological Sciences, Zhejiang University, Hangzhou, 310058, Zhejiang, China\par
\smallskip
$^{\dagger}$These authors contributed equally to this work.\par
$^{*}$Correspondence: Guanying Huo (huoguanying@hhu.edu.cn) and Ning Ma (maning@him.cas.cn).
\end{flushleft}
\section*{Abstract}
During rotator cuff injury rehabilitation, patients practise reaching within a range prescribed by their therapist. Virtual targets based on therapist-guided reaching positions can help patients repeat these exercises during self-directed practice. We developed a virtual reality (VR) system for therapist-calibrated reaching practice and evaluated target-coordinate consistency, patient acceptability, and guidance needs. Therapists guided patients to appropriate reaching positions and saved the three-dimensional controller coordinates as individualised targets. During practice, the system presented the targets, provided visual feedback, and recorded target events and headset and controller poses. The retrospective evaluation included 11 patients with rotator cuff injuries and used training logs, patient questionnaires, and therapist observations. All recorded targets in the 11 comparable sessions matched the coordinates saved during therapist assessment within the specified tolerance. Nine patients provided feedback on 10 sessions, rating training as acceptable in seven and expressing willingness to continue in eight. Therapists rated patients as able to practise without continuous one-to-one guidance in two sessions and partly able in eight. The system carried therapist-calibrated reaching targets into repeated VR practice and recorded task events and device poses for review. Patient feedback and therapist observations support the preliminary feasibility of this training workflow.

\medskip\noindent\textbf{Keywords:} virtual reality; rotator cuff injury; shoulder rehabilitation; therapist calibration; movement recording; patient acceptability
\clearpage
\section{Introduction}

Rotator cuff injuries can make everyday tasks such as reaching for an object painful or difficult. A systematic review found rotator cuff abnormalities on imaging even in asymptomatic shoulders, with prevalence estimates varying widely across populations and imaging modalities.~\cite{Sanders2025RotatorCuff} Tears may be partial or full thickness and may arise through age-related degeneration or acute trauma.~\cite{aaos2025} Imaging alone cannot establish how far a patient can comfortably reach. Pain, active range of motion and strength help the therapist select positions that the patient can practise at each stage of rehabilitation.

Management includes exercise-based nonoperative care and, when indicated, surgical repair followed by staged rehabilitation.~\cite{desmeules2025,aaos2025,ref1} Exercise progression after repair is tailored to tissue healing and patient factors, and published protocols differ in the timing of movement.~\cite{ref1,mazuquin2021} During a supervised visit, a therapist can guide the patient's hand to an appropriate position, observe how the patient reaches it, and adjust the task. Carrying that prescription into independent practice is a separate step. The patient must judge where to stop and how long to hold, while the therapist has limited information about individual attempts between supervised sessions.

Digital rehabilitation programmes after rotator cuff repair have combined independent exercise with therapist contact.~\cite{ref2,correia2022} A meta-analysis found greater gains in shoulder abduction with virtual reality (VR) than with conventional rehabilitation, but no significant differences in pain or patient-reported function.~\cite{AlHossan2026DigitalRehabilitation} In a randomised trial of patients with partial tears, adding VR-assisted task-oriented training to physiotherapy produced a statistically greater short-term improvement in Disabilities of the Arm, Shoulder and Hand (DASH) scores. The between-group difference of 3.93 points fell below the published minimal clinically important difference.~\cite{Canli2026VRTaskOriented} After repair of small-to-medium supraspinatus tears, a trial that matched exercise content, dose and therapist supervision found no broader functional advantage of VR delivery.~\cite{Wu2026VirtualRealityRotatorCuff}

Studies of immersive shoulder rehabilitation have examined therapist acceptance of VR exercises.~\cite{longo2023} A related design question is how to select targets for each patient. T{\"u}re and colleagues used recorded reaching trajectories from stroke survivors to optimise target placement and evaluated the approach primarily through retrospective simulation.~\cite{Ture2026PersonalizedTargetPlacement} In shoulder rehabilitation, a therapist can guide the patient's hand to a suitable endpoint during assessment. The engineering question is whether the system can preserve that specific endpoint when the patient practises independently.

We developed a VR system that saves the controller coordinates at therapist-selected endpoints in the patient's training plan. During practice, the system retrieves the plan, presents the targets and records task events and device poses. Consistent with recommendations for early evaluation of VR interventions, we assessed feasibility.~\cite{ref6} We retrospectively examined training logs and clinical observations from 11 patients with rotator cuff injuries to determine whether training targets matched the saved coordinates and to characterise task execution, controller movement, patient acceptability and guidance needs.

\section{Methods}

\subsection{Design and participants}

We retrospectively evaluated clinical observation forms and training logs for 11 patients with rotator cuff injuries at Zhejiang Provincial Tongde Hospital. Ten patients contributed one session and one contributed two (19 August to 21 September 2026, China Standard Time). We linked clinical visits to device exports by confirmed patient identity and local date, selecting the task with analysable target events and behaviour records when several tasks shared a visit date.

Patients provided written informed consent. The Ethics Committee of Zhejiang Provincial Tongde Hospital approved the study (\mbox{2026-281-JY}). The analysis used de-identified records. The available records did not consistently identify surgical status or rehabilitation stage.

\begin{figure}[!htbp]\centering
\includegraphics[width=0.84\linewidth,height=0.50\textheight,keepaspectratio]{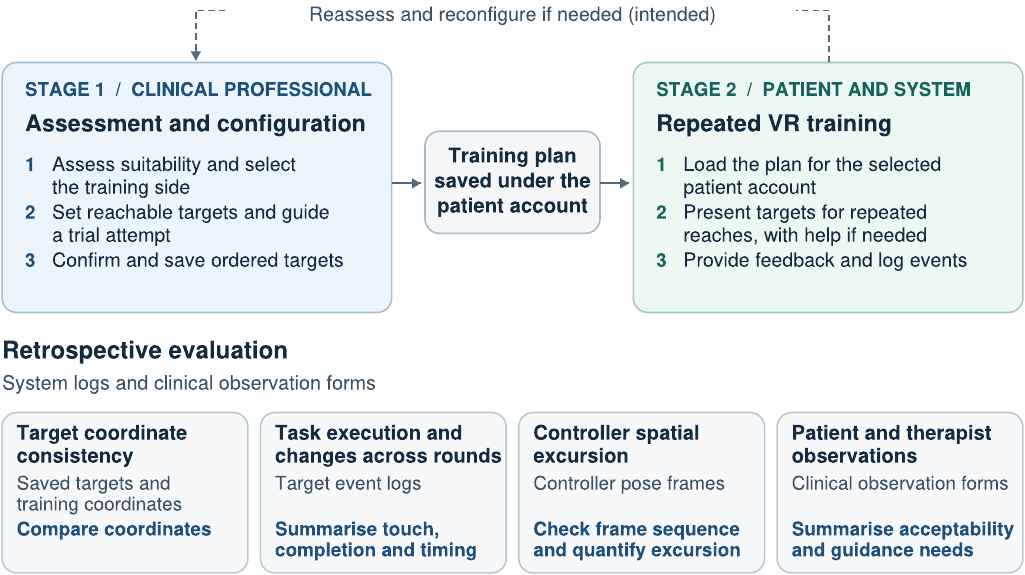}
\caption{Clinical workflow and evaluation domains. The dashed arrow indicates reassessment when needed}
\label{fig:1}
\end{figure}

\subsection{Therapist calibration and self-directed practice}

Fig.~\ref{fig:1} shows the workflow. The therapist selects the training side, guides the patient to suitable positions and records the controller's three-dimensional coordinates. The therapist can edit points and test the task before saving the plan under the patient's account. At the start of practice the application loads the corresponding plan, presents targets and gives visual feedback. The next target follows a registered completion or timeout. The therapist can assist and recalibrate as needed.

The therapist can select the training side, set target count and positions, adjust hit radius and hold duration, set rounds, and choose fixed or random order. Target position sets reach direction and extent. Radius defines proximity to the target centre, and hold duration specifies the time needed to register completion (Table~\ref{tab:settings}).~\cite{ref7}

\begin{table}[!htbp]\small\centering
\caption{Therapist-configurable parameters and settings observed during training}
\label{tab:settings}
\begin{tabular}{@{}p{0.22\linewidth}p{0.41\linewidth}p{0.29\linewidth}@{}}
\toprule
Parameter & Configuration and purpose & Settings in the study records \\ \midrule
Training side & Select the left or right arm for calibration and practice. & Limb identifiers were retained as exported. \\
Target count and position & Add, undo or clear recorded positions to define the number and location of reaching targets. & Three-dimensional target coordinates were available. \\
Hold threshold & Specify how long a target must be held for completion. & 2.0\,s in all 260 events. \\
Hit radius & Specify the target region around the endpoint. & 0.07 in export coordinate units in all events. \\
Training rounds & Set the number of passes through the target set. & Round identifiers were recorded. \\
Target order & Choose fixed or random presentation. & Selected order mode was unavailable. \\
Target timeout & Advance to the next target if the current target remains incomplete at 10\,s. & 10.0\,s in all 260 events. \\ \bottomrule
\end{tabular}
\end{table}

\begin{figure}[!htbp]\centering
\includegraphics[width=0.83\linewidth,height=0.55\textheight,keepaspectratio]{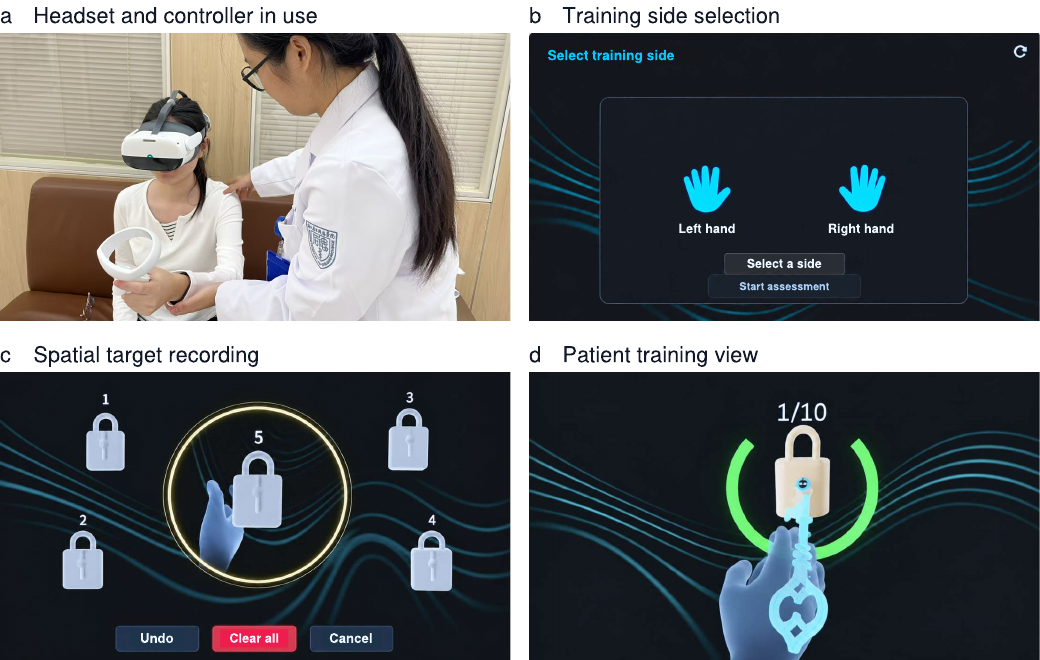}
\caption{VR equipment and interfaces for calibration and practice. (a) Therapist guiding the forearm of a seated user wearing the headset and holding a controller. (b) Selection of the training side. (c) Recording of spatial targets. (d) Patient-facing reaching task with visual feedback}
\label{fig:interfaces}
\end{figure}

A PICO Neo3 headset and handheld controllers (Pico Technology Co., Ltd.) presented the task and supplied the positions and orientations for recording. The training controller's position was used to save targets and detect acquisition. Fig.~\ref{fig:interfaces} shows the equipment and interfaces.

\begin{figure}[!htbp]\centering
\includegraphics[width=\linewidth]{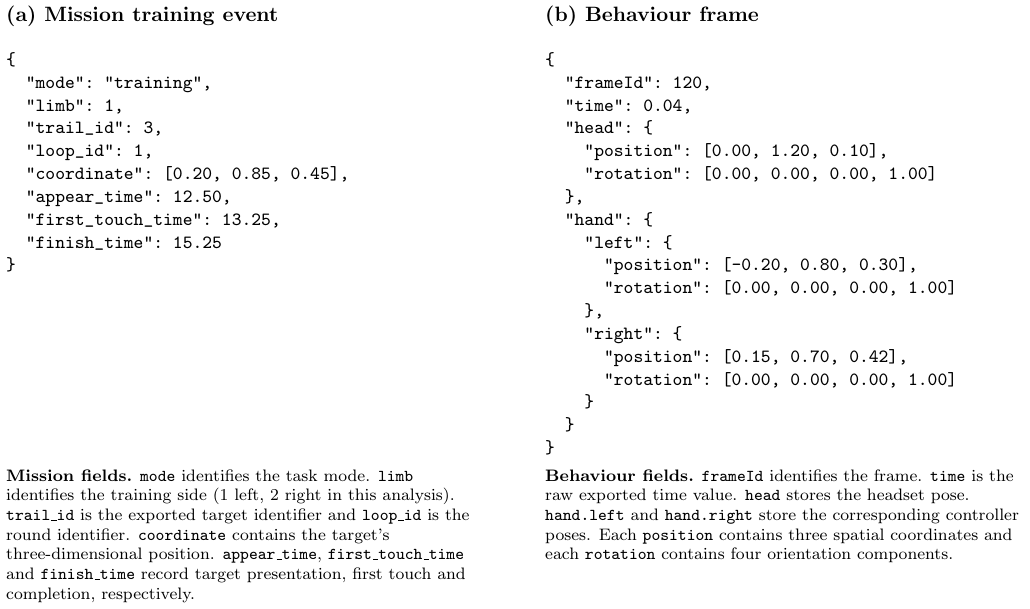}
\caption{Decoded JSON examples with synthetic values. (a) Target event. (b) Headset and controller pose frame, with the raw time value}
\label{fig:json}
\end{figure}

\subsection{Training records and coordinate comparison}

We joined the October export to task folders by index identifier and decoded nested JSON payloads. Mission records contained saved targets and event data, and behaviour records contained frame identifiers and headset and controller poses (Fig.~\ref{fig:json}). Negative touch or completion times marked absent timestamps.

For a training session $q$, an eligible assessment record $s$ came from the same patient account, ended at or before the indexed training start and contained a point with the same limb and target identifiers for every recorded training event. For each event $e$, we computed the distance to the nearest eligible saved point in $s$. The session statistic was the smallest worst-event distance across eligible records:
\begin{equation}
\label{eq:coordinate}
D_q=\min_{s\in C(q)}\max_{e\in E(q)}
\min_{p\in P_s(l_e,j_e)}\|\mathbf{x}_e-\mathbf{x}_p\|_2 .
\end{equation}
Here $C(q)$ denotes eligible assessments, $E(q)$ denotes training events, and $P_s(l_e,j_e)$ denotes saved points with matching limb and target identifiers. Agreement required $D_q\leq10^{-6}$ in export coordinate units. The primary comparison pooled plan entries within each assessment and used untransformed coordinates. Sensitivity analyses selected the most recent eligible assessment by indexed end time and compared its plans separately. Negative controls used earlier cross-account records containing all required limb and target keys.

We grouped target events by whether they had a completion timestamp, a touch timestamp only or neither. Time to touch and time to completion were measured from the target appearance timestamp. We checked for decreasing and repeated frame identifiers in export order. Inclusive event start and end identifiers defined pose windows with consecutive frames and finite controller positions. Limb code 1 was mapped to the left controller and code 2 to the right controller using the affected side in the clinical register where available.

For each event, we calculated the 95th percentile of the controller's Euclidean distance from its first recorded position in the window:
\begin{equation}
R_{95}=Q_{0.95}\left(\left\{\|\mathbf{p}_i-\mathbf{p}_0\|_2\right\}_{i=0}^{N-1}\right),
\end{equation}
where $\mathbf{p}_i$ is the controller position at frame $i$ and $N$ is the number of frames. This spatial excursion is expressed in export coordinate units. We first took the median across events for each patient and then summarised the patient medians. We repeated the summary after excluding events with an adjacent-frame displacement greater than 0.5 export units and, separately, after restricting the analysis to patients with documented affected side. The shared event and pose clock was unresolved, so this analysis used frame identifiers and spatial positions.

\subsection{Patient feedback and therapist observation}

Patients rated comprehension, interface cues and operation, acceptability, and willingness to continue. Therapists rated adherence, guidance needs, workflow fit, and continued use. Each item offered three responses, and each section included a free-text field. Appendix~\ref{app:questionnaire} provides an English translation of the blank form used to collect these outcomes.

We summarised affected side from the clinical register and the first available Constant--Murley pain, daily activity and mobility subscores. The blank assessment form appears in Appendix~\ref{app:constant-murley}. The study workbook recorded strength in clinical grades.~\cite{constant1987}

\subsection{Descriptive analysis}

Observation categories were counted by session and summarised again using the first complete observation per patient. We counted distinct limb and target keys and rounds per session. Completion proportions used logged events as the denominator. We summarised presentation-to-touch, presentation-to-completion and touch-to-completion intervals using medians and interquartile ranges (IQRs) at event and patient levels. Same-session targets were paired across rounds when limb, target and coordinates matched and the key appeared once per round. We counted completion transitions and summarised median round 2 minus round 1 differences per patient for pairs with both timestamps. We used applicable STROBE items.~\cite{vonelm2007}

\section{Results}

\subsection{Clinical characteristics}

Table~\ref{tab:clinical} summarises affected side and the first available shoulder assessment for each of the 11 patients.

\begin{table}[!htbp]\small\centering
\caption{Available clinical characteristics of the 11 patients}
\label{tab:clinical}
\setlength{\tabcolsep}{4pt}
\begin{tabularx}{\columnwidth}{@{}>{\raggedright\arraybackslash}X p{0.47\columnwidth}@{}}
\toprule
Characteristic & Summary \\ \midrule
Affected side & Left 5, right 4, missing 2 \\
Pain subscore (0--15) & Median 10 (range 5--10), $n=11$ \\
Daily activity subscore (0--20) & Median 12 (range 9--19), $n=11$ \\
Mobility subscore (0--40) & Median 20 (range 12--38), $n=11$ \\
Strength grade & Grade 4 in 5, grade 5 in 4, missing 2 \\
\bottomrule
\end{tabularx}
\end{table}

\begin{figure}[!htbp]\centering
\includegraphics[width=0.97\linewidth]{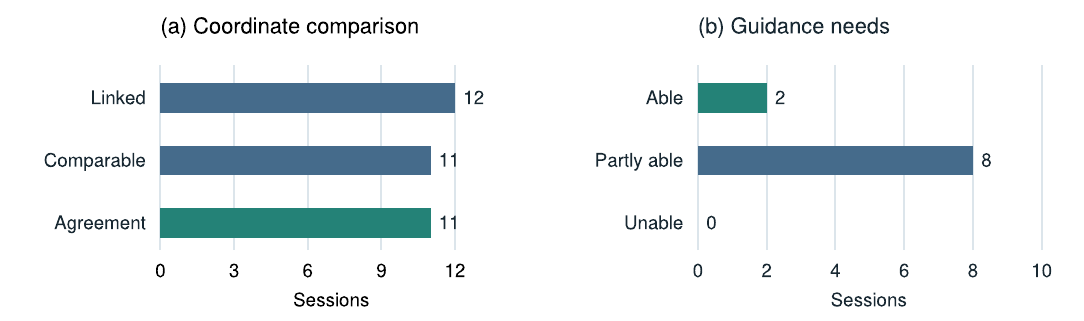}
\caption{Target-coordinate comparison and reported guidance needs. (a) Each bar represents sessions from the same cohort at successive stages of the coordinate comparison. (b) Therapist responses to the question about practice without continuous one-to-one guidance, among 10 sessions with responses}
\label{fig:clinicalresults}
\end{figure}

\subsection{Session linkage and target-coordinate agreement}

All 12 sessions linked to training records containing mission and behaviour data. In the 11 comparable sessions, all 246 training target events matched the saved coordinates (Fig.~\ref{fig:clinicalresults}a). Maximum within-session deviations ranged from $1.01\times10^{-8}$ to $9.21\times10^{-8}$ export units. The remaining session's earlier same-account assessment lacked a required key. Selecting the most recent eligible assessment yielded the same result, with one matching plan per assessment. None of the 30 eligible cross-account control pairs (nine sessions) matched. The smallest control deviation was 0.282 export units.

\subsection{Recorded task execution}

Across 12 sessions, the system logged 260 target presentations. Of these, 149 had a completion timestamp, 16 had a touch timestamp only, and 95 had neither timestamp. Median time from appearance to first touch was 1.68\,s (IQR 0.75--4.07\,s, 165 events). Median time from appearance to recorded completion was 3.84\,s (IQR 2.79--6.25\,s, 149 events). Across the 12 sessions, the median session completion proportion was 54.4\% (IQR 31.7--84.0\%, range 16.7--100\%). Sessions contained 5--18 distinct limb and target keys (median 11), and all contained two recorded rounds. In one session with five distinct targets, the logs showed three different outcomes within the first round. Target 1 had no touch or completion timestamp, target 2 was first touched 7.13\,s after presentation and completed at 9.13\,s, and target 3 was first touched at 8.62\,s and had no completion timestamp. 

The behaviour export contained 53,762 frames. All 12 sessions contained at least one inversion of frame order in the file, and none contained a repeated frame identifier.

\begin{figure}[!htbp]\centering
\includegraphics[width=0.98\linewidth]{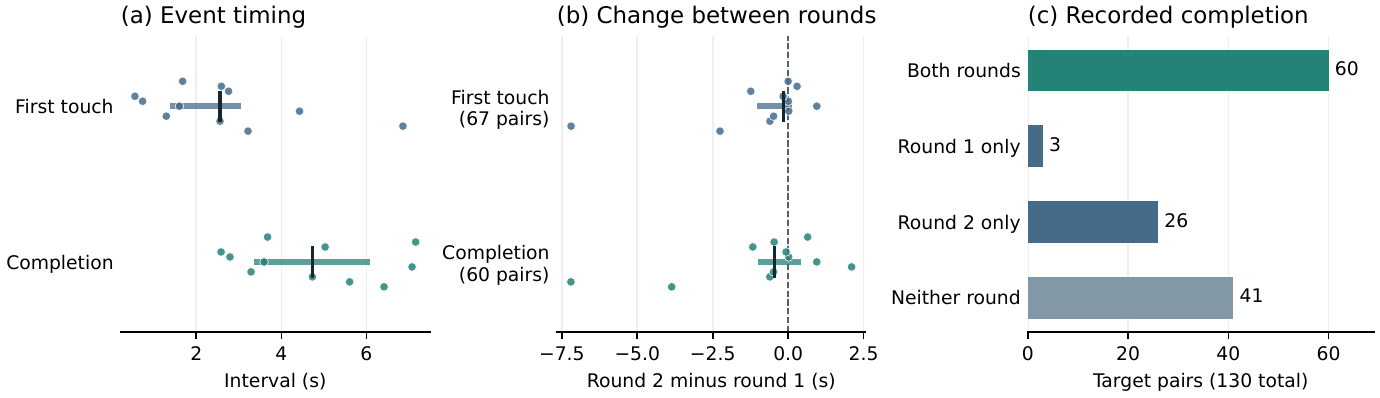}
\caption{Timing and completion across two training rounds. (a) Time from target presentation to first touch or recorded completion. Each point is one patient's median across eligible events. (b) Each point is one patient's median of round 2 minus round 1 differences for targets with the required timestamps in both rounds (67 pairs for first touch and 60 for completion). Negative values indicate shorter intervals in round 2. Horizontal bars show the interquartile range and vertical marks show the median across 11 patients in panels (a) and (b). (c) Completion timestamp status for 130 same-target pairs}
\label{fig:eventtiming}
\end{figure}

\subsection{Event timing and repeated targets}

Among the 149 events with both timestamps, the median interval from first touch to recorded completion was 1.992\,s (IQR 1.990--1.993\,s). Across 11 patient medians, time to first touch was 2.56\,s (IQR 1.45--2.99\,s) and time to recorded completion was 4.73\,s (IQR 3.44--6.01\,s).

All 260 events formed 130 same-target pairs across the two rounds in 12 sessions. Completion was recorded in both rounds for 60 pairs, in round 1 only for three, in round 2 only for 26, and in neither round for 41. Both rounds provided touch times for 67 pairs and completion times for 60 pairs. Across the 11 patient-level medians, the median round 2 minus round 1 difference was $-0.17$\,s (IQR $-0.92$ to 0.01\,s) for first touch and $-0.47$\,s (IQR $-0.89$ to 0.33\,s) for completion. For each measure, seven patients had a shorter median interval in round 2 and four had a longer interval.

Fig.~\ref{fig:eventtiming} summarises timing and completion transitions.

\subsection{Controller spatial excursion}

All 260 events had complete indexed pose windows, with 49--242 frames per event. The clinical side agreed with the limb-code mapping in all 10 sessions with a documented side. Across the 11 patient medians, the median controller excursion was 0.372 export units (IQR 0.303--0.472). After excluding one event with an adjacent-frame displacement greater than 0.5 units, the median was 0.372 (IQR 0.303--0.467). Restricting the analysis to the nine patients with a documented side yielded a median of 0.328 (IQR 0.285--0.379).

\begin{table}[!htbp]\small\centering
\caption{Patient feedback and therapist observations in 10 sessions from nine patients}
\label{tab:feedback}
\begin{tabular}{@{}p{0.41\linewidth}p{0.15\linewidth}p{0.18\linewidth}p{0.16\linewidth}@{}}
\toprule
Item & \multicolumn{3}{l}{Response options and counts} \\ \midrule
\multicolumn{4}{@{}l}{\textbf{Patient feedback}} \\
Ease of understanding the task & Easy (6) & Moderate (2) & Difficult (2) \\
Clarity of cues and ease of operation & Good (6) & Fair (3) & Poor (1) \\
Overall acceptability & Acceptable (7) & Neutral (3) & Unacceptable (0) \\
Willingness to continue if advised & Willing (8) & No preference (2) & Unwilling (0) \\ \midrule
\multicolumn{4}{@{}l}{\textbf{Therapist observation}} \\
Adherence to movement instructions & Met (2) & Mostly met (8) & Not met (0) \\
Practice without continuous one-to-one guidance & Able (2) & Partly able (8) & Unable (0) \\
Fit with existing workflow & Suitable (7) & Mostly suitable (3) & Unsuitable (0) \\
Recommendation for continued use & Recommend (4) & After adjustment (6) & Do not recommend (0) \\ \bottomrule
\end{tabular}
\end{table}

\subsection{Acceptability and guidance requirements}

All eight items were available for 10 sessions from nine patients (Table~\ref{tab:feedback}). Patients rated the task easy in six sessions and training acceptable in seven. They were willing to continue in eight. Therapists rated practice without continuous one-to-one guidance as possible in two sessions and partly possible in eight (Fig.~\ref{fig:clinicalresults}b). They recommended continuing as configured in four sessions and after adjustment in six. Free-text fields were blank. Using first complete observations, six of nine patients rated training as acceptable and seven were willing to continue. Therapists rated two of nine as able and seven as partly able to practise without continuous guidance.

\section{Discussion}

Agreement held with the most recent eligible record and with its plans evaluated separately. Cross-account controls with compatible keys showed larger differences. A persistent identifier would link each training record directly to the assessment used to configure the plan.

Agreement between saved and retrieved coordinates shows that the software preserved the prescribed targets. It does not quantify how accurately the PICO Neo3 tracked the controller in physical space. That question requires simultaneous measurements of the controller against an independent spatial reference.~\cite{ref4} For example, Iso and colleagues compared reaching trajectories recorded by VRactice with Vicon motion capture in healthy adults.~\cite{Iso2026VRValidation} Their results apply to the system they tested. Even an accurately tracked hand can reach the same endpoint through different combinations of shoulder, elbow and trunk movement. Estimating shoulder angles would require additional segment measurements and validation against reference joint angles.~\cite{ref5}

Therapist ratings showed that the workflow should accommodate intermittent guidance. Seven sessions were rated as fitting the workflow, and six were recommended for continued use after adjustment. Round 2 yielded more recorded completions, while paired timing changes varied. These short-term differences may reflect familiarisation, assistance or starting position.

This small, single-centre series assessed immediate feasibility. Two sessions lacked observation responses and one patient contributed repeat feedback. The distinction between adding VR to therapy and changing how the same exercises are delivered matters when interpreting clinical outcomes.~\cite{AlHossan2026DigitalRehabilitation,Canli2026VRTaskOriented,Wu2026VirtualRealityRotatorCuff} A future trial could compare therapist-calibrated VR with conventional practice using the same prescribed reaches, exercise dose and therapist supervision. Recording assistance and staff time alongside pain and shoulder function at follow-up would help determine whether the workflow changes the support patients need and whether any functional gains are clinically meaningful.

\section{Conclusion}

The therapist-calibrated VR system translated individualised reaching positions into repeatable exercises for patients with rotator cuff injuries. All recorded training targets matched the saved assessment coordinates in the 11 comparable sessions. Target events and controller poses provided a record of practice for review. Patients generally found the exercises acceptable and expressed willingness to continue, and therapists identified how much guidance patients needed. Together, these findings support the feasibility of a workflow in which therapists set the targets and patients practise the prescribed exercises in VR.

\section*{Declarations}
\subsection*{Ethical statement}
The study was approved by the Ethics Committee of Zhejiang Provincial Tongde Hospital (Approval No. \mbox{2026-281-JY}).

All participants provided written informed consent to participate.

\subsection*{Competing interests}
The authors declared no potential conflicts of interest with respect to the research, authorship, and/or publication of this article.

\section*{Acknowledgements}
This research was supported by the National Natural Science Foundation of China (Grant Nos. 62571179 and U2441254); the Joint Fund Project of Tongde Hospital of Zhejiang Province and Hangzhou Institute of Medicine, Chinese Academy of Sciences (Grant Nos. 2025LHJJ06 and 2025LHJJ14); and the Hangzhou Institute of Medicine, Chinese Academy of Sciences (Grant No. 2025QD44).

\section*{Data availability statement}
De-identified data and analysis code are available from the corresponding authors upon reasonable request, subject to ethics approval and applicable data-protection requirements.

\clearpage
\appendix
\input{appendix_questionnaire.tex}
\clearpage
\input{appendix_constant_murley.tex}
\clearpage
\small\setlength{\bibsep}{3pt}
\bibliographystyle{unsrtnat}
\bibliography{references}
\end{document}

%% file: appendix_questionnaire.tex
\section{Clinical observation form for individualised VR shoulder rehabilitation}
\label{app:questionnaire}
\begingroup
\setlength{\parindent}{0pt}
\newcommand{\choice}[1]{\mbox{\(\square\)~#1}}
English translation of the blank Chinese form. The Chinese version was used for data collection. This translation covers the patient and therapist observation items reported in the article.\par\medskip
Patient name or code: \rule{35mm}{0.4pt}\hfill Training date: \rule{32mm}{0.4pt}\par\smallskip
Session number: \rule{18mm}{0.4pt}\hfill Affected side: \choice{Left}\quad\choice{Right}\quad\choice{Bilateral}\par\smallskip
Therapist: \rule{38mm}{0.4pt}\hfill Diagnosis: \rule{45mm}{0.4pt}

\subsection*{Patient feedback}
\renewcommand{\arraystretch}{1.3}
\begin{tabularx}{\linewidth}{@{}X >{\raggedright\arraybackslash}p{0.43\linewidth}@{}}
\toprule
Item & Response options \\ \midrule
Was the VR training task easy to understand? & \choice{Easy} \enspace \choice{Moderate} \enspace \choice{Difficult} \\
How clear were the VR target cues and how easy was the system to operate? & \choice{Good} \enspace \choice{Fair} \enspace \choice{Poor} \\
Was this VR training session acceptable overall? & \choice{Acceptable} \enspace \choice{Neutral} \enspace \choice{Unacceptable} \\
Would you be willing to continue using VR if your therapist considered it appropriate? & \choice{Willing} \enspace \choice{No preference} \enspace \choice{Unwilling} \\
\bottomrule
\end{tabularx}
\par\medskip Additional comments or discomfort: \hrulefill

\subsection*{Therapist observation}
\begin{tabularx}{\linewidth}{@{}X >{\raggedright\arraybackslash}p{0.43\linewidth}@{}}
\toprule
Item & Response options \\ \midrule
Did the patient's movements meet the prescribed exercise requirements? & \choice{Met} \enspace \choice{Mostly met} \enspace \choice{Not met} \\
Could the patient practise without continuous one-to-one guidance? & \choice{Able} \enspace \choice{Partly able} \enspace \choice{Unable} \\
Was this training approach suitable for the existing clinical rehabilitation workflow? & \choice{Suitable} \enspace \choice{Mostly suitable} \enspace \choice{Unsuitable} \\
Would you recommend continued VR training for this patient? & \choice{Recommend} \enspace \choice{Recommend after adjustment} \enspace \choice{Do not recommend} \\
\bottomrule
\end{tabularx}
\par\medskip Adjustments needed or other observations: \hrulefill
\endgroup

%% file: appendix_constant_murley.tex
\section{Constant--Murley shoulder assessment form}
\label{app:constant-murley}
\begingroup
\small
\setlength{\parindent}{0pt}
\setlength{\tabcolsep}{4pt}
\newcommand{\cmblank}{\rule{13mm}{0.4pt}}
\newcommand{\cmcheck}{\ensuremath{\square}}

English translation of the blank Chinese form, based on Constant and Murley.~\cite{constant1987} Higher scores indicate better shoulder function. The form specifies 100 points: pain 15, daily activities 20, range of motion 40, and strength 25.\par\smallskip
Patient code: \cmblank\hfill Date: \cmblank\hfill Assessor: \cmblank\par
Assessment time: \cmcheck~Baseline \quad \cmcheck~End of assessment period

\medskip\textbf{A. Pain (15 points)}\par
\begin{tabularx}{\linewidth}{@{}Xcc@{}}
\toprule
Pain severity & Points & Select \\ \midrule
None & 15 & \cmcheck \\
Mild & 10 & \cmcheck \\
Moderate & 5 & \cmcheck \\
Severe & 0 & \cmcheck \\ \bottomrule
\end{tabularx}
Pain score: \cmblank~/ 15

\medskip\textbf{B. Activities of daily living (20 points)}\par
\begin{tabularx}{\linewidth}{@{}p{0.20\linewidth}>{\raggedright\arraybackslash}X l c@{}}
\toprule
Item & Response options & Points & Score \\ \midrule
Ability to work & No significant limitation / Moderate limitation / Severe limitation & 4 / 2 / 0 & \cmblank \\
Recreation or sport & No significant limitation / Moderate limitation / Severe limitation & 4 / 2 / 0 & \cmblank \\
Sleep & Unaffected / Occasionally disturbed / Disturbed every night & 2 / 1 / 0 & \cmblank \\
Comfortable reach height & Waist / Xiphoid / Neck / Top of head / Above head & 2 / 4 / 6 / 8 / 10 & \cmblank \\ \bottomrule
\end{tabularx}
Daily activities score: \cmblank~/ 20

\medskip\textbf{C. Shoulder range of motion (40 points)}\par
\textit{Forward flexion and abduction.} Score active, pain-free range.\par
\begin{tabularx}{\linewidth}{@{}Xcccccc@{}}
\toprule
Range & $0$--$30^\circ$ & $31$--$60^\circ$ & $61$--$90^\circ$ & $91$--$120^\circ$ & $121$--$150^\circ$ & $151$--$180^\circ$ \\ \midrule
Points & 0 & 2 & 4 & 6 & 8 & 10 \\ \bottomrule
\end{tabularx}
Flexion: \cmblank$^\circ$, score \cmblank~/ 10\hfill Abduction: \cmblank$^\circ$, score \cmblank~/ 10

\clearpage
\textbf{C. Shoulder range of motion (continued)}\par\medskip
\textit{External rotation.} Award 2 points for each completed manoeuvre, up to 10 points.\par
\begin{tabularx}{\linewidth}{@{}Xcc@{}}
\toprule
Manoeuvre & Points & Completed \\ \midrule
Hand behind head, elbow forward & 2 & \cmcheck \\
Hand behind head, elbow back & 2 & \cmcheck \\
Hand on top of head, elbow forward & 2 & \cmcheck \\
Hand on top of head, elbow back & 2 & \cmcheck \\
Full elevation from the hand-on-head position & 2 & \cmcheck \\ \bottomrule
\end{tabularx}
External rotation score: \cmblank~/ 10\par\medskip

\textit{Internal rotation.} Score the highest anatomical landmark reached by the back of the hand or thumb.\par
\begin{tabularx}{\linewidth}{@{}Xcc@{}}
\toprule
Landmark & Points & Select \\ \midrule
Lateral thigh & 0 & \cmcheck \\
Buttock & 2 & \cmcheck \\
Lumbosacral junction & 4 & \cmcheck \\
Waist (approximately L3) & 6 & \cmcheck \\
T12 level & 8 & \cmcheck \\
Interscapular region & 10 & \cmcheck \\ \bottomrule
\end{tabularx}
Internal rotation score: \cmblank~/ 10\hfill Total range-of-motion score: \cmblank~/ 40

\medskip\textbf{D. Strength (25 points)}\par
Use a dynamometer with the shoulder abducted to approximately $90^\circ$ and the palm facing down. Take the highest of three consecutive measurements. Score zero if the test position cannot be reached. Award 1 point per pound, up to 25 points. For kilograms, multiply by 2.2 and cap the result at 25 points.\par
\begin{tabularx}{\linewidth}{@{}XXXX@{}}
\toprule
Trial 1 & Trial 2 & Trial 3 & Maximum \\ \midrule
\cmblank~kg & \cmblank~kg & \cmblank~kg & \cmblank~kg \\ \bottomrule
\end{tabularx}
Strength score: \cmblank~/ 25

\medskip\textbf{Total score}\par
\begin{tabularx}{\linewidth}{@{}XXXXX@{}}
\toprule
Pain & Daily activities & Range of motion & Strength & Total \\ \midrule
\cmblank~/ 15 & \cmblank~/ 20 & \cmblank~/ 40 & \cmblank~/ 25 & \cmblank~/ 100 \\ \bottomrule
\end{tabularx}
\medskip
Remarks: \hrulefill
\endgroup